\PassOptionsToPackage{sort&compress}{natbib}
\documentclass[3p,10pt,number]{elsarticle}
\usepackage{lmodern}
\usepackage{times}
\usepackage{microtype}
\usepackage{amsmath,amssymb}
\usepackage{graphicx}
\usepackage{float}
\usepackage{hyperref}
\hypersetup{hidelinks,hypertexnames=false}
\journal{Reliability Engineering \& System Safety}
\begin{document}
\begin{frontmatter}
\title{Designing Reliable Systems of Indispensable Functions: Redundancy, Capacity, and Catastrophe Risk under Shared Failures}
\author[example]{Jiachen Qian}
\author[example]{Jinhong Zhang}
\author[example]{Guolin Sun}
\author[example]{Runchuan Zhang}
\author[example]{Yanling Wu}
\author[example]{Jun Li\corref{cor1}}
\ead{ljcj007@ysu.edu.cn}
\affiliation[example]{State Key Laboratory of Metastable Materials Science and Technology,
	Hebei Key Laboratory of Microstructural Material Physics, 
	School of Science, Yanshan University, Qinhuangdao, 066004, China}
\cortext[cor1]{Corresponding author.}
\date{\today}
\begin{abstract}
In water-supply, energy, production-network, and ecological systems, some functions are indispensable: redundancy in other functions cannot compensate for a shortage in a given function, and shared failure domains can cause multiple functions to fail simultaneously. We develop a symmetric reliability design model that jointly optimizes the number of sources per function, reserved capacity, and the number of shared failure domains, minimizing total cost subject to a prescribed lower bound on the probability that all functions succeed simultaneously. For independent functions, the leading cost scale is governed by low-output behavior: sources may fail completely, may remain active but produce arbitrarily little, or may have a positive output floor; these cases lead to distinct cost-growth laws. For shared failure domains, fewer or larger domains save interface costs but increase common-failure exposure, whereas more domains raise interface costs but make fluctuations in available shared domains easier to compensate. We identify an asymptotic threshold: on one side, cost is dominated by shared-domain interfaces; on the other, by private redundancy; at the threshold, the two coefficients add. In the domain-dominated regime, we derive asymptotic scaling laws for the number of sources, the number of domains, and capacity, and establish an asymptotic relation between excess cost and the negative logarithm of the probability of large-scale failure. At finite size, integer search and conservative probability bounds compare same-budget candidates and certify feasible constructions within the stated design class, rather than claiming finite-size global risk optimality. Overall, the paper reframes reliability of indispensable functions as a joint design problem involving output variability, shared failures, cost, and collective catastrophe risk.
\end{abstract}
\end{frontmatter}

\section{Introduction}\label{sec:introduction}
A facility requires both cooling and treated water. A backup pump can compensate for a single pump failure, but a shared power outage can disable the pumps for both services. Consequently, two systems that satisfy the same reliability target can differ sharply in how many functions they lose simultaneously. This distinction matters because redundancy within a function does not necessarily protect against failures that are correlated across functions.

Sources can compensate for one another within a function, whereas distinct functions may all be indispensable. In ecology, species with different environmental responses can stabilize ecosystem functioning, yet sustaining multiple functions may require a wider set of species \cite{yachi1999,tilman2006,hector2007,isbell2011}. In production networks, firms may switch suppliers, but a shortage of an essential input can propagate downstream \cite{barrot2016,carvalho2021,acemoglu2012}. Reliability investments can also shape such networks \cite{elliott2022}. These examples share a common structure: substitutability operates within a function, while complementarity and shared exposure operate across functions.

Redundancy allocation has been studied for discrete and continuous performance levels \cite{tian2009,li2022,zhang2026,sharifi2022,sharifi2024}, including robust designs and large systems \cite{zhang2022robust,kolowrocki2011}. Failures can spread through interdependent networks \cite{buldyrev2010,parshani2011,parshani2010,gao2011} or arise simultaneously from common shocks \cite{marshall1967,levitin2017,ling2021,goyal2024}. We study the latter mechanism. However, existing work typically treats either within-function redundancy or across-network propagation, and less is known about how the lower tail of source output and the sharing structure of failure domains jointly determine cost and collective risk when every function is indispensable.

As the number of indispensable functions grows, two design questions become central: how many sources should each function have, and how widely should these sources be spread across independent failure domains? The first choice is governed by the lower tail of source output: a source may fail completely, may remain active but produce arbitrarily little, or may have a positive output floor. The second choice is governed by the tradeoff between interface costs and common-failure exposure: fewer or larger domains save interface costs but increase the risk of widespread loss, whereas more domains raise interface costs but make fluctuations in available shared domains easier to compensate. We connect the first choice to the lower tail of output and the second to the probability of widespread loss, and we analyze how these two mechanisms interact in a symmetric design with shared failure domains.

This paper makes four contributions. First, we develop a symmetric reliability design model for \(m\) indispensable functions, each supplied by \(k\) independent nonnegative sources whose outputs add, with shared failure domains modeled by independent gates. The design jointly chooses the number of sources, reserved capacity, and the number of shared domains under a fixed lower bound on the probability that all functions succeed simultaneously. Second, for independent functions, we show that a zero-output atom, an atom-free power-law lower tail, and a positive output floor lead to distinct minimum per-function cost scales, namely \(L\), \(L/\ln L\), and \(O(1)\), where \(L=\ln m\). Third, for growing symmetric designs with shared failure domains, we identify an asymptotic threshold at which domain-interface penalties and private-redundancy penalties exchange dominance; at the threshold, the two minimized coefficients add. In the domain-dominated regime, we derive asymptotic scaling laws for the number of sources, the number of domains, and capacity, and we relate excess cost to the negative logarithm of the probability of large-scale failure. Fourth, at finite size, we use integer search with conservative probability bounds to compare same-budget candidates and to certify feasible constructions within the stated design class, rather than claiming finite-size global risk optimality.

Overall, the paper reframes the reliability problem of indispensable functions from single-point redundancy allocation to a joint design problem involving output variability, shared failures, cost, and collective catastrophe risk. The resulting framework provides interpretable and certifiable theoretical foundations and design tools for balancing system reliability and collective catastrophe risk under resource constraints.

\section{Reliability and the extent of loss}\label{sec:model}
Following multistate reliability models \cite{barlow1978,kuo2000,coit1996,andiappan2019}, we give each of $m$ functions $k$ sources sharing capacity $C>0$ equally. Their output factors $Y_{ji}\ge0$ are independent and same distributed. Each function must meet its own demand $\tau>0$,
\begin{equation}\tag{1}\label{eq:output}
	X_j=\frac Ck\sum_{i=1}^kY_{ji},\qquad X_j\ge\tau\ \hbox{for success}.
\end{equation}
At fixed $C$, adding sources divides the same capacity among more units. Raising $C$ scales all outputs. The law of $Y_{ji}$ stays fixed and may allow values above one. For a familiar design $(k,C)$, the costs per function and for the system are
\begin{equation}\tag{2}\label{eq:cost}
	b(k,C)=fk+cC^\gamma,\qquad B_{\rm tot}=mb,
\end{equation}
where $f,c,\gamma>0$. Let $F_m$ be the fraction of functions with $X_j<\tau$. We require $S_m=\Pr(F_m=0)\ge1-\delta$ and measure widespread loss by $\Pr(F_m>\theta)$ for fixed $0<\theta<1$. For independent functions with shortage probability $h=\Pr(X_j<\tau)$,
\begin{equation}\tag{3}\label{eq:reliability}
	S_m=(1-h)^m\ge1-\delta\quad\Longleftrightarrow\quad
	h\le\delta_m=1-(1-\delta)^{1/m}.
\end{equation}
Thus $h=O(1/m)$. Write $L=\ln m$, $t=-\ln\delta_m=L+O(1)$, and let $b_m^*$ be the infimum cost per function over feasible symmetric designs. All parameters, including $0<\delta<1$, are fixed. Initially $Y$ has a mass $\epsilon\in(0,1)$ at zero and conditional positive output $W$ \cite{dunn2005}. Set $\lambda=-\ln\epsilon$.

\begin{figure}[!htb]
\centering
\includegraphics[width=0.83\linewidth]{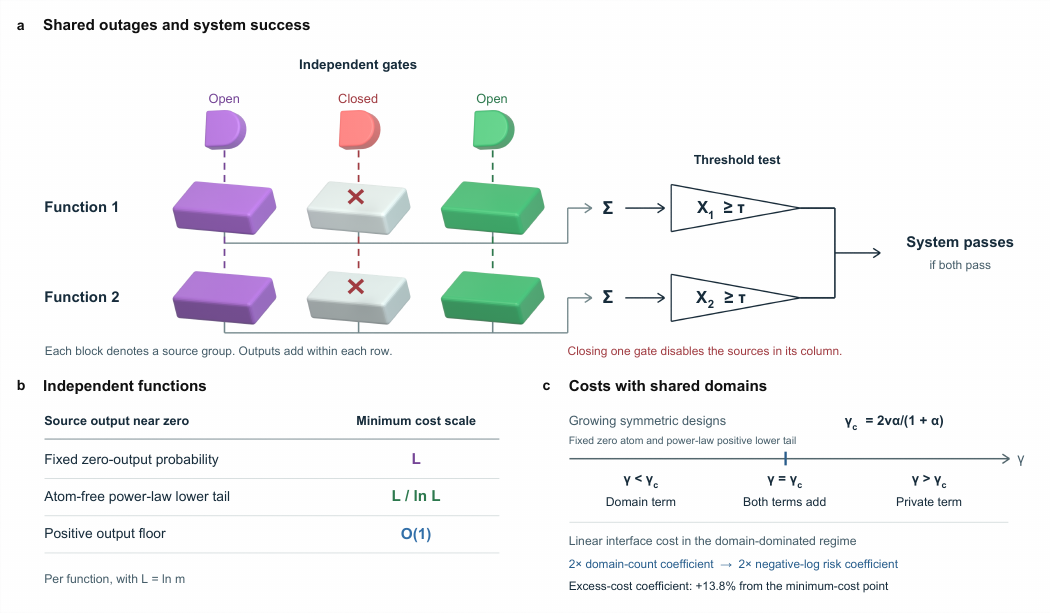}
\caption{Shared outages and cost scales. (a) Blocks in a row supply one function. Closing the middle gate removes its $r$ sources from each row. (b) Minimum cost per independent function. (c) Dominant correction for growing symmetric designs with $0<\delta<1/2$ and $\nu>1/2$. }
\label{fig:1}
\end{figure}

\section{How low output sets the cost of redundancy}\label{sec:lower_tail}
If all $k$ sources invalid, capacity cannot prevent a shortage. The bounds $\epsilon^k\le h\le e^{-t}$ require $k\ge t/\lambda$. Matching constructions give the leading cost $(f/\lambda)L$ in Fig.~1b. For binary output ($W=1$) or any $W$ kept away from zero, the first correction has order $(L\ln L)^{\gamma/(\gamma+1)}$. Section~S1 of the Supplementary Material optimizes over integer counts, allowing the threshold in the large-deviation estimate to vary with the design \cite{bahadur1960,petrov1965,chaganty1993}.

When positive output can be arbitrarily small, even many working sources may together fall short. Suppose $W$ has mean one and a continuous distribution function with
\begin{equation}\tag{4}\label{eq:power_class}
	F_W(y)=a_0y^\alpha[1+o(1)],\qquad y\downarrow0,
	\quad a_0,\alpha>0.
\end{equation}
The lower tail enters through the constants
\begin{equation}\tag{5}\label{eq:power_constants}
	\begin{aligned}A_0&=a_0\Gamma(\alpha+1),&
		B_0&=(1-\epsilon)A_0/\epsilon,\\
		a&=\frac{\alpha}{\alpha+1},&
		D&=(\alpha+1)(B_0/\alpha^\alpha)^{1/(\alpha+1)}.\end{aligned}
\end{equation}
For large $s$, the smallest outputs dominate $\mathbb E e^{-sY}$. Equation~(4) yields $\ln\mathbb E e^{-sY}=-\lambda+B_0s^{-\alpha}+o(s^{-\alpha})$. With $z=\tau/C$, a Chernoff bound \cite{chernoff1952} and exponential tilting \cite{touchette2009} give matching estimates (Sec.~S2),
\begin{equation}\tag{6}\label{eq:power_tail}
	\begin{gathered}\ln h(k,C)=-\lambda k+Dkz^a+o(kz^a),
		\\ z\to0,\quad kz^a\to\infty.\end{gathered}
\end{equation}
The first term accounts for complete outage. The second reflects shortages despite positive output. Under tilting, the expected number of positive outputs is of order $kz^a$, which can grow as the sum threshold $kz$ falls (Fig.~2).

Offsetting the second term costs $HLC^{-a}$ in extra sources to leading order. Minimizing $HLC^{-a}+cC^\gamma$ gives
\begin{equation}\tag{7}\label{eq:continuous_constants}
	\begin{aligned}H&=fD\tau^a/\lambda^2,&
		C_0&=(aH/\gamma c)^{1/(\gamma+a)},\\
		E&=HC_0^{-a}+cC_0^\gamma,&
		p&=\gamma/(\gamma+a).\end{aligned}
\end{equation}
Every optimal design in this class satisfies
\begin{equation}\tag{8}\label{eq:continuous_cost}
	\begin{aligned}b_m^*&=(f/\lambda)L+EL^p+o(L^p),\\
		C^*&\sim C_0L^{1/(\gamma+a)},\\
		k^*-L/\lambda&\sim(H/f)C_0^{-a}L^p.\end{aligned}
\end{equation}
For $\epsilon=0$ the leading cost changes. If $F_Y(y)\sim a_0y^\alpha$ near zero, then $b_m^*\sim(f\gamma/\alpha)L/\ln L$. If $Y$ itself has a positive floor $y_0=\operatorname{ess\,inf}Y$, one source with $C=\tau/y_0$ suffices and $b_m^*\to f+c(\tau/y_0)^\gamma$ (Sec.~S2). These results connect small-deviation estimates \cite{rozovsky2020} to the best resource allocation.

\begin{figure}[!htb]
	\centering
	\includegraphics[width=0.92\linewidth]{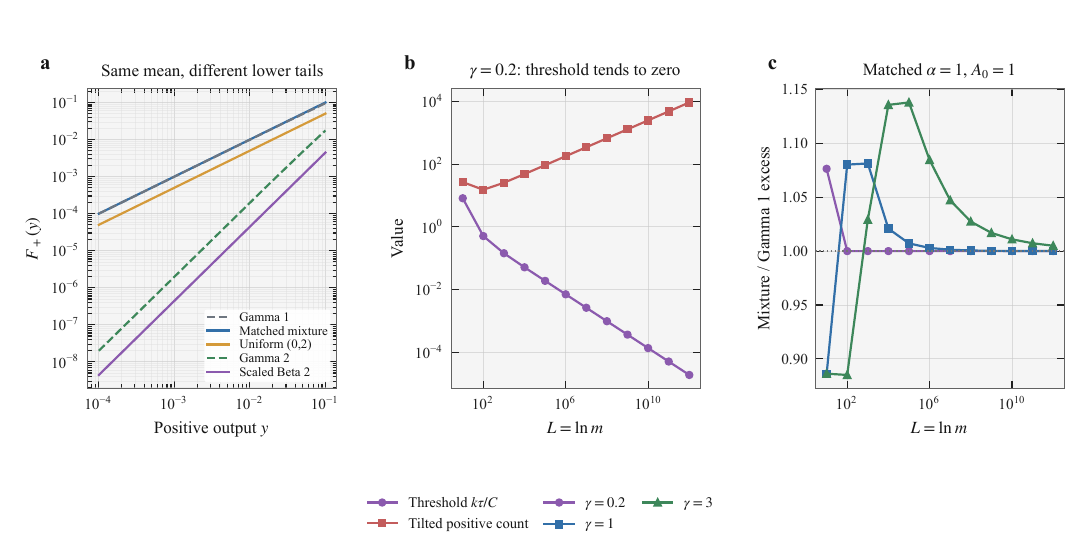}
	\caption{Lower tails at fixed mean. (a) Distributions of $W$. (b) Sum threshold and expected number of positive outputs under tilting for the uniform mixture at $\gamma=0.2$. (c) Ratio of excess costs above $fL/\lambda$ for feasible mixture and exponential designs with matched $\alpha$ and $a_0$.}
	\label{fig:4}
\end{figure}

\section{Shared failure domains}\label{sec:shared_risk}
A common shock can disable sources across several functions \cite{marshall1967,li2010ccf,yu2007,levitin2017}. Each column in Fig.~1a is a domain. Gates are independent of one another and of source outputs. Each closes with probability $q\in(0,1)$, deleting $r$ sources from every row. Each function has $k=dr$ sources in $d$ domains. The number of open gates is $A\sim\mathrm{Bin}(d,p_g)$, with $p_g=1-q$.

A function needs at least $n=\lceil\tau k/C\rceil$ working binary sources. Given $A$, functions fail independently with probability $h_n(rA)$, where $h_n(N)=\Pr\{\mathrm{Bin}(N,1-\epsilon)<n\}$. Each domain costs $g>0$ per function. At the least capacity for $n$, averaging over $A$ gives
\begin{equation}\tag{9}\label{eq:growing_shared_system}
	S_m=\mathbb E\{[1-h_n(rA)]^m\},\qquad
	b=fdr+gd+c(\tau dr/n)^\gamma.
\end{equation}
For $0<\delta<1/2$ and $d\to\infty$, reliability depends on the lower quantile $p_gd-z_\delta\sqrt{p_gqd}+o(\sqrt d)$, with $z_\delta=\Phi_{\rm N}^{-1}(1-\delta)$ for the standard normal distribution. Each missing domain consumes $r$ available sources. At $k\sim L/(p_g\lambda)$, covering gate fluctuations costs $A_{\rm d}\sqrt{rL}$ and interfaces cost $B_{\rm d}L/r$ to leading order. Their balance gives
\begin{equation}\tag{10}\label{eq:domain_growth_constants}
	\begin{aligned}A_{\rm d}&=\frac{fz_\delta\sqrt q}{p_g\sqrt\lambda},
		&B_{\rm d}&=\frac g{p_g\lambda},\\
		R_{\rm d}&=(2B_{\rm d}/A_{\rm d})^{2/3},
		&D_{\rm d}&=(p_g\lambda R_{\rm d})^{-1},\\
		E_{\rm d}&=A_{\rm d}\sqrt{R_{\rm d}}+B_{\rm d}/R_{\rm d}.\end{aligned}
\end{equation}
For $0<\gamma<2$, the capacity cost can be kept below this order. The optimal cost and allocation then satisfy
\begin{equation}\tag{11}\label{eq:domain_growth_optimum}
	\begin{aligned}b_{*,\mathrm{grow}}
		&=\frac f{p_g\lambda}L+E_{\rm d}L^{2/3}+o(L^{2/3}),\\
		r_*&\sim R_{\rm d}L^{1/3},
		&d_*&\sim D_{\rm d}L^{2/3}.\end{aligned}
\end{equation}
Here $b_{*,\mathrm{grow}}$ gives the accurate asymptotic lower bound over feasible symmetric designs with $d\to\infty$. The allocation laws hold for every such sequence attaining
\begin{equation}\tag{12}\label{eq:domain_full_attainment}
	\frac{b_m-fL/(p_g\lambda)}{L^{2/3}}\longrightarrow E_{\rm d}.
\end{equation}
For $q=1/2$ and $\delta<1/4$, Eq.~(11) also holds when optimizing over all symmetric designs. When $q<\delta$, a single domain can instead achieve a lower leading cost $fL/\lambda$ (Sec.~S3).

Conditional on $A$, the failed count is binomial with parameters $m$ and $h_n(rA)$. Its first two moments along Eq.~(12) give, with $\kappa=-D_{\rm d}\ln q>0$,
\begin{equation}\tag{13}\label{eq:domain_risk_rates}
	\begin{aligned}\ln\mathbb EF_m&=-\kappa L^{2/3}+o(L^{2/3}),\\
		\ln\operatorname{Var}F_m&=-\kappa L^{2/3}+o(L^{2/3}),\\
		\ln\frac{\operatorname{Var}F_m}{(\mathbb EF_m)^2}
		&=+\kappa L^{2/3}+o(L^{2/3}).\end{aligned}
\end{equation}
The mean and variance decay at the same logarithmic rate as $q^d$, the probability that all gates close. The squared mean decays faster. Thus $F_m$ vanishes in mean square while its relative variance grows, a lack of self-averaging \cite{wiseman1995,aharony1996,wiseman1998,torres2020}. Figure~3 shows feasible designs based on a Berry--Esseen bound \cite{korolev2010}.

\begin{figure}[!htb]
	\centering
	\includegraphics[width=0.92\linewidth]{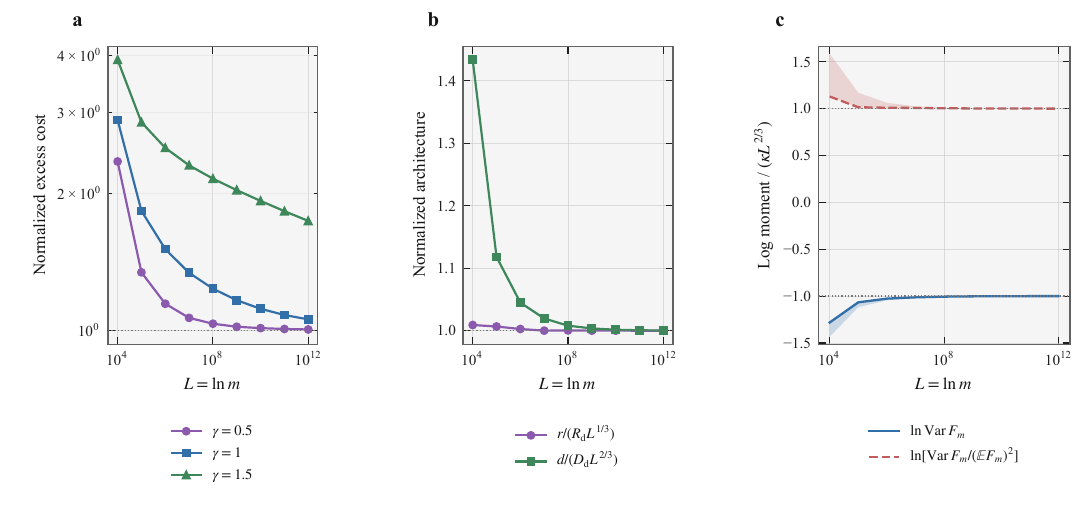}
	\caption{Binary sources. (a) Excess cost in units of $E_{\rm d}L^{2/3}$ for 27 feasible designs. (b) Counts $r,d$ relative to Eq.~(11). (c) Bounds on the logarithms of the variance and relative variance in units of $\kappa L^{2/3}$. Panels (b,c) use $\gamma=1$. Here $q=0.5$, $\delta=0.05$, $\epsilon=0.08$, $f=0.1$, $g=0.5$, $c=\tau=1$.}
	\label{fig:7}
\end{figure}

\section{When does cost determine the domain count?}\label{sec:joint_mechanisms}
Even when a gate opens, its sources may provide too little. Retain the mass $\epsilon$ at zero and take $W$ from Eq.~(4). Given $A$, a function fails with probability $h_A=\Pr\{\sum_{i=1}^{rA}Y_i<\tau k/C\}$, so $S_m=\mathbb E(1-h_A)^m$. The per-function cost is $b_m=fk+I(d)+cC^\gamma$, where the finite, nonnegative fee satisfies $I(d)\sim gd^\nu$ with $\nu>1/2$.

Near the lower gate quantile, a fraction $p_g+o(1)$ of the sources is available. Each available source then costs about $f/p_g$ and the effective capacity is about $p_g C$. These factors change $H$ in Eq.~(7) to $H_g$. Minimizing the private term $H_gLC^{-a}+cC^\gamma$ in Fig.~1c gives
\begin{equation}\tag{14}\label{eq:main_joint_constants}
	\begin{aligned}
		H_g&=H/p_g^{1+a},\qquad
		C_g=(aH_g/\gamma c)^{1/(\gamma+a)},\\
		E_g&=H_gC_g^{-a}+cC_g^\gamma,\qquad
		p=\gamma/(\gamma+a).
	\end{aligned}
\end{equation}
The domain term balances $QL/\sqrt d$ for gate fluctuations against $gd^\nu$ for interfaces. Its minimum is $E_\nu L^{\chi_\nu}$ at $d\sim D_\nu L^{s_\nu}$, with
\[
\begin{aligned}
	Q&=\frac{fz_\delta\sqrt q}{p_g^{3/2}\lambda},&
	\chi_\nu&=\frac{2\nu}{2\nu+1},&
	s_\nu&=\frac{2}{2\nu+1},\\
	D_\nu&=\left(\frac{Q}{2\nu g}\right)^{s_\nu},&
	E_\nu&=(2\nu+1)gD_\nu^\nu .
\end{aligned}
\]
For $0<\delta<1/2$ and $d\to\infty$, comparison with the private minimum $E_gL^p$ gives
\begin{equation}\tag{15}\label{eq:main_joint_cost}
	b_{*,{\rm grow}}-\frac{fL}{p_g\lambda}=
	\begin{cases}
		E_\nu L^{\chi_\nu}+o(L^{\chi_\nu}),&\gamma<2\nu a,\\
		(E_\nu+E_g)L^{\chi_\nu}+o(L^{\chi_\nu}),&\gamma=2\nu a,\\
		E_gL^p+o(L^p),&\gamma>2\nu a .
	\end{cases}
\end{equation}
At $\gamma_c=2\nu a$, the same exponents . The two terms depend separately on the scaled domain count and capacity, so their minimum coefficients add (Fig.~4). As in Eq.~(11), $q=1/2$ and $\delta<1/4$ suffice for optimality over all symmetric designs. Section~S4 explains both cost laws with one construction.

Consider feasible sequences with $d\to\infty$ that attain the correction coefficient in Eq.~(15). For $\gamma\le\gamma_c$ we must have $d\sim D_\nu L^{s_\nu}$ and $r\sim L^{1-s_\nu}/(p_g\lambda D_\nu)$. For $\gamma\ge\gamma_c$ we need $C\sim C_gL^{1/(\gamma+a)}$. Above the boundary both domain costs must be $o(L^p)$, giving
\[
L^{1-p/\nu}=o(r),\qquad r=o(L^{2p-1}).
\]
For every $\beta$ in $\max\{0,1-p/\nu\}<\beta<2p-1$, a design with $r\asymp L^\beta$ attains both cost terms. If $p>\nu$, any fixed integer $r\ge1$ also works.

\begin{figure}[!htb]
	\centering
	\includegraphics[width=0.91\linewidth]{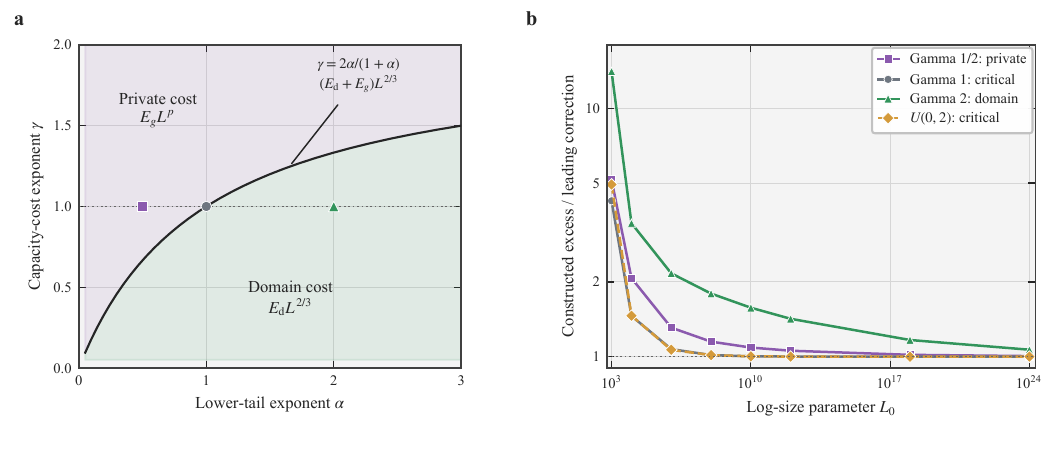}
	\caption{Linear interfaces. (a) The two corrections are equal in order on $\gamma=2\alpha/(1+\alpha)$. (b) Excess cost of feasible designs divided by the leading correction in Eq.~(15). Gamma laws have shape and rate $\alpha$. The uniform law has $\alpha=1$. Each law uses eight sizes $m=\lceil e^{L_0}\rceil$. Parameters follow Fig.~3 with $\gamma=1$.}
	\label{fig:8}
\end{figure}

\subsection{How many functions fail together?}
Closing all gates forces $F_m=1$. Together with Markov's inequality this gives $q^d\le\Pr(F_m>\theta)\le\mathbb EF_m/\theta$. For $\nu=1$ the bounds agree to leading logarithmic order along binary designs satisfying Eq.~(12) and continuous designs attaining Eq.~(15) with $\gamma\le2a$. Hence
\begin{equation}\tag{16}\label{eq:macro_loss_rate}
	\ln\Pr(F_m>\theta)=-\kappa L^{2/3}+o(L^{2/3}).
\end{equation}
For independent functions at $h=\delta_m$ the log probability is $-\theta m\ln m+O(m)$ (Sec.~S5). With shared domains, one set of outages can affect all $m$ functions.

Write $\Delta b_m=b_m-fL/(p_g\lambda)$. For linear fees at the domain optimum, $E_{\rm d}=3gD_{\rm d}$. Interfaces take one third of this correction. For binary output with $\gamma<2$ or continuous positive output with $\gamma<2a$,
\begin{equation}\tag{17}\label{eq:macro_cost_tradeoff}
	-\ln\Pr(F_m>\theta)\sim
	\frac{-\ln q}{3g}\,\Delta b_m.
\end{equation}
For continuous positive output at $\gamma=2a$ the ratio becomes $\kappa/(E_{\rm d}+E_g)$. For general $\nu$, every growing design attaining Eq.~(15) has $-\ln\Pr(F_m>\theta)\sim(-\ln q)d$ (Sec.~S5). Thus when $p>\nu$, fixed $r$ gives a power law in $m$, whereas $r\asymp L^\beta$ with admissible $\beta>0$ gives slower decay with $d\asymp L^{1-\beta}$. Both designs reach the same first two cost terms.

\section{The cost of reducing collective risk}\label{sec:pareto}
Under Eq.~(4) with $0<\delta<1/2$ and $\gamma<\gamma_c$, fix $d\sim yL^{s_\nu}$, $y>0$. The least attainable coefficient of $\Delta b_m$ on the $L^{\chi_\nu}$ scale is $\Phi(y)=Qy^{-1/2}+gy^\nu$ (Sec.~S6). Increasing $y$ up to $D_\nu$ lowers cost and risk together. Beyond $D_\nu$, reducing risk requires a larger budget. With $u=y/D_\nu\ge1$, the Pareto frontier is
\begin{equation}\tag{18}\label{eq:main_pareto}
	\begin{aligned}
		\frac{\Delta b_m}{E_\nu L^{\chi_\nu}}&\to
		\frac{2\nu u^{-1/2}+u^\nu}{2\nu+1},\\
		\frac{-\ln\Pr(F_m>\theta)}{(-\ln q)D_\nu L^{s_\nu}}&\to u.
	\end{aligned}
\end{equation}
Near $u=1$, the cost ratio is $1+\nu(u-1)^2/4+O((u-1)^3)$. A small increase in domain count improves the risk exponent to first order at a second-order cost. For $\nu=1$, moving to $u=2$ doubles the exponent and raises the first cost correction by $13.8\%$ (Fig.~5a). At $\gamma=\gamma_c$, the cost coefficient shifts to $\Phi(y)+E_g$.

\subsection{A finite budget}
At finite $m$, partial outages matter. We minimize $\Pr(F_m>1/2)$ separately for $r=1$ and $r\ge2$ under identical restrictions $b\le B$ and $S_m\ge0.95$. In Figs.~5b and 5c, $W\sim\mathrm{Exp}(1)$, $\epsilon=0.08$, $q=0.5$, $\tau=1$, and $b=dr+0.5d^{3/4}+0.01C^{9/4}$. These parameters give $p=9/11>\nu=3/4$. Section~S7 assesses all gate states and bounds the minimum risk in each class.

For $m=100$ and $B=50$, the optimal pairs $(d,r)=(36,1)$ and $(20,2)$ give majority-loss probabilities of approximately $1.06\times10^{-8}$ and $2.00\times10^{-5}$. The latter uses 40 sources per function instead of 36, yet its risk is about $1.88\times10^3$ times as large. For $(36,1)$, all gates close with probability only $1.46\times10^{-11}$. Most majority losses occur with at least one gate open.

\begin{figure}[H]
	\centering
	\includegraphics[width=0.93\linewidth]{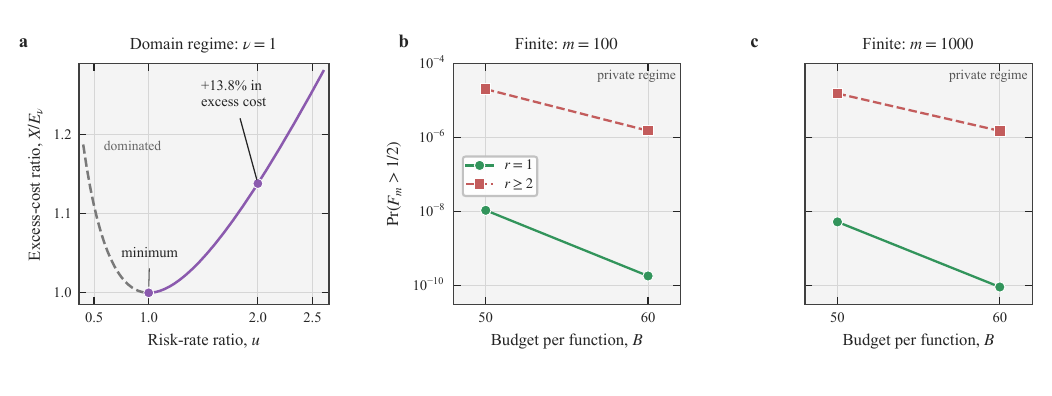}
	\caption{Cost and risk. (a) Asymptotic frontier for $\nu=1$, $\gamma<\gamma_c$. The solid branch is efficient. (b,c) Minimum majority-loss risk at equal budgets for $\gamma>\gamma_c$. Markers show feasible upper bounds for the two classes. Table~S1 gives the optimal allocations on both sides of the boundary.}
	\label{fig:11}
\end{figure}

\section{Discussion and Conclusions}

A source count alone says little about collective risk. For independent functions with equal shares, the lower tail of source output governs the leading cost of protecting an individual function. Under shared independent gates, the number of domains, together with the gate statistics, controls the logarithmic decay rate of widespread loss. In the domain-dominated regime, minimizing the leading cost correction fixes the leading domain count; at the boundary, the domain and private-redundancy corrections add. Above the boundary, private redundancy dominates, and changes in smaller-order terms can in principle alter the risk-decay rate; a quantitative characterization requires the private-dominated analysis.

Our model assumes fixed source-output laws, symmetric designs, conditional independence given the gates, and interface costs of order \(d^\nu\). Relaxing these assumptions is a natural next step. Transport and recovery can modify how failures propagate \cite{bohn2007,gao2016}. When sources share environmental conditions or upstream suppliers \cite{loreau2008,dhyne2021}, a central design question is which outages could disable both a source and its proposed backup. These extensions would preserve the paper's central message: collective risk is governed jointly by the lower tail of source output and the sharing structure of failure domains, not by redundancy alone.

\bibliographystyle{elsarticle-num}
\bibliography{references}
\end{document}


\setlength{\abovedisplayskip}{5pt plus 2pt minus 1pt}
\setlength{\belowdisplayskip}{5pt plus 2pt minus 1pt}
\setlength{\abovedisplayshortskip}{2pt plus 1pt}
\setlength{\belowdisplayshortskip}{4pt plus 1pt minus 1pt}
\begin{frontmatter}
\title{Supplementary material for\\Designing Reliable Systems of Indispensable Functions: Redundancy, Capacity, and Catastrophe Risk under Shared Failures}
\author[example]{Jiachen Qian}
\author[example]{Jinhong Zhang}
\author[example]{Guolin Sun}
\author[example]{Runchuan Zhang}
\author[example]{Yanling Wu}
\author[example]{Jun Li\corref{cor1}}
\ead{ljcj007@ysu.edu.cn}
\affiliation[example]{State Key Laboratory of Metastable Materials Science and Technology,
	Hebei Key Laboratory of Microstructural Material Physics, 
	School of Science, Yanshan University, Qinhuangdao, 066004, China}
\cortext[cor1]{Corresponding author.}

\end{frontmatter}
\renewcommand{\thesection}{S\arabic{section}}
\renewcommand{\thesubsection}{\thesection.\arabic{subsection}}
\renewcommand{\thetable}{S\arabic{table}}
\renewcommand{\theequation}{S\arabic{equation}}

\section{Binary output and a floor on positive output}\label{sec:binary}
Let $L=\ln m$, $t=-\ln\delta_m=L+O(1)$ and $\lambda=-\ln\epsilon$. For independent functions with binary sources, the number of working sources is $Z\sim\mathrm{Bin}(k,1-\epsilon)$. Demand is met at equality, so the least capacity for threshold $n=\lceil\tau k/C\rceil$ is $\tau k/n$. We minimize $fk+c(\tau k/n)^\gamma$ over integers $1\le n\le k$ subject to
\begin{equation}\label{eq:binary}
 h=\Pr(Z<n)=\epsilon^k Q_\omega(k,\ell)\le e^{-t},\qquad
 Q_\omega(k,\ell)=\sum_{j=0}^\ell\binom kj \omega^j,\quad
 \omega=\frac{1-\epsilon}{\epsilon},\quad \ell=n-1.
\end{equation}
Taking $n=1$, $k=\lceil t/\lambda\rceil$ gives a feasible cost $U$. A cheaper design has $k\le U/f$, so the minimum exists. For $\ell\to\infty$ and $\ell/k\to0$, the ratio of successive terms, earlier to later, is at most $\ell/[\omega(k-\ell+1)]\to0$. The last term and Stirling's formula give
\begin{equation}\label{eq:sparse}
 \ln Q_\omega=\ell\ln(k/\ell)+\ell(1+\ln\omega)-\tfrac12\ln(2\pi\ell)
       +O(\ell^2/k+1/\ell+\ell/k).
\end{equation}
Write $p_\gamma=\gamma/(\gamma+1)$, $R=(t\ln t)^{p_\gamma}$, $U_t=R/\ln t$ and
\begin{equation}\label{eq:binarycoef}
 A_\gamma=\frac{f}{(\gamma+1)\lambda},\quad B_\gamma=c(\tau/\lambda)^\gamma,\quad
 s_\gamma=(\gamma B_\gamma/A_\gamma)^{1/(\gamma+1)},\quad
 K_\gamma=A_\gamma s_\gamma+B_\gamma s_\gamma^{-\gamma}.
\end{equation}
For fixed $\eta>0$, take $n=\lfloor s_\gamma U_t\rfloor$ and $k=\lceil t/\lambda+[s_\gamma/((\gamma+1)\lambda)+\eta]R\rceil$. Equation~\eqref{eq:sparse} gives $\ln h=-t-\lambda\eta R+o(R)$. The cost is $ft/\lambda+(K_\gamma+f\eta)R+o(R)$. Let $t\to\infty$ and then $\eta\downarrow0$.

Conversely, $\epsilon^k\le h$ and the cost bound imply $k=t/\lambda+O(R)$, $n=\Omega(U_t)$ and $\ln Q_\omega=O(R)$. If $\ell/k$ stayed above a small fixed $\theta>0$ on a subsequence, the term at $j=\lfloor\theta k\rfloor$ would be at least $(\omega k/j)^j$, with logarithm of order $t$ for $\theta<\omega$. Thus $\ell=o(k)$. The bound $\ln Q_\omega\ge\ell\ln(\omega k/\ell)$ then excludes $\ell\ge t^\beta$ for any $p_\gamma<\beta<1$ since the right side is increasing for $\ell<\omega k/e$. Hence $\ln(\omega k/\ell)\ge(1-\beta)\ln t+O(1)$ and $n=\Theta(U_t)$.

On this scale $\ln Q_\omega=n\ln t/(\gamma+1)+o(R)$ uniformly. The errors $O(n\ln\ln t+n^2/k+\ln k)$ include the shift from $\ell$ to $n$. With $s=n/U_t$, feasibility gives a cost of at least $ft/\lambda+(A_\gamma s+B_\gamma s^{-\gamma})R+o(R)$. The bracket has its unique minimum at $s_\gamma$. Matching the bound and subtracting the capacity charge gives
\begin{equation}\label{eq:binaryopt}
 \begin{aligned}
 b_m^*&=ft/\lambda+K_\gamma R+o(R),& n_*&\sim s_\gamma U_t,\\
 k_*-t/\lambda&\sim s_\gamma R/[(\gamma+1)\lambda],&
 C_*&\sim\tau(t\ln t)^{1/(\gamma+1)}/(\lambda s_\gamma).
 \end{aligned}
\end{equation}
\paragraph{A floor conditional on positive output}
Let $y_0=\operatorname{ess\,inf}W>0$, $x=\tau k/C$ and $r_\eta=\Pr(W\le y_0+\eta)>0$. Conditioning on the number of working sources bounds $h$ between
\[
 \epsilon^k Q_{\omega r_\eta}(k,\lceil x/(y_0+\eta)\rceil-1)
 \le h\le \epsilon^k Q_\omega(k,\lceil x/y_0\rceil-1),
\]
with sums capped at $k$. Both weights give the same leading term in Eq.~\eqref{eq:sparse}. The cost correction is therefore bounded by the binary coefficients at demands $\tau/(y_0+\eta)$ and $\tau/y_0$. Letting $\eta\downarrow0$ after $t\to\infty$ gives $K_\gamma$ evaluated at $\tau/y_0$.

\section{Shortages from low positive output}\label{sec:tail}
Assume Eq.~(4) and use the constants in Eqs.~(5) and (7). The threshold $z=\tau/C$ approaches the support endpoint as capacity grows. In saddlepoint calculations \cite{daniels1954,lugannani1980} such motion can change the tilted limit law \cite{jin1999}. Here the expected number of positive outputs under the tilted law controls concentration.

\paragraph{Tail estimate}
Write $\psi(s)=\mathbb E e^{-sW}$ and $\phi(s)=\epsilon+(1-\epsilon)\psi(s)$. Integration by parts gives $\psi(s)=\int_0^\infty e^{-u}F_W(u/s)\,du\sim A_0s^{-\alpha}$. For $j=1,2$ the same substitution yields
\[
 \mathbb E[W^je^{-sW}]\sim a_0\alpha\Gamma(\alpha+j)s^{-\alpha-j}.
\]
Indeed, the rescaled kernel is $(u^j-ju^{j-1})e^{-u}$. Near zero $F_W(x)\le Kx^\alpha$ gives domination, and the remainder is exponentially small. No density is needed. Under $dP_s/dP=e^{-sY}/\phi(s)$ the mean $\mu_s=-(\ln\phi)'(s)$ decreases strictly from $1-\epsilon$ to zero. Solving $\mu_s=z$ gives $s\sim(\alpha B_0/z)^{1/(\alpha+1)}$ and
\begin{equation}\label{eq:tilt}
 \ln\phi(s)=-\lambda+B_0s^{-\alpha}+o(s^{-\alpha}),\qquad
 \sup_{s\ge0}\{-sz-\ln\phi(s)\}=\lambda-Dz^a+o(z^a).
\end{equation}
This gives the Chernoff upper bound in Eq.~(6). For the lower bound let $V=kz^a\to\infty$, $\eta=V^{-1/4}$ and move the tilted mean just below the threshold to $(1-\eta)z$. Since $\pi_s=P_s(Y>0)\sim B_0s^{-\alpha}$, $k\pi_s\asymp V$. The moment estimates give $\operatorname{Var}_sY/\mu_s^2=O(1/\pi_s)$. For $T_k=\sum_iY_i$, Chebyshev's inequality and change of measure yield
\begin{equation}\label{eq:change}
 \begin{aligned}
 P_s\{(1-2\eta)kz\le T_k<kz\}&=1-O(V^{-1/2}),\\
 \Pr(T_k<kz)&\ge\phi(s)^k e^{s(1-2\eta)kz}[1-O(V^{-1/2})].
 \end{aligned}
\end{equation}
The shift costs $O(\eta V)=o(V)$ in the logarithm. This proves Eq.~(6) even for $kz\to0$.

\paragraph{Optimization}
For fixed $k$, $h(k,C)$ is continuous for $C>0$ and tends to $\epsilon^k$ from above. A finite feasible capacity exists precisely when $\epsilon^k<e^{-t}$. A cost bound restricts $k$ to finitely many values and bounds $C$ above, while $h\to1$ as $C\downarrow0$. The minimum is attained. For fixed $\eta_0>0$ take
\begin{equation}\label{eq:private}
 C=C_0t^{1/(\gamma+a)},\qquad
 k=\left\lceil t/\lambda+
       [D\tau^a C_0^{-a}/\lambda^2+\eta_0]t^p\right\rceil .
\end{equation}
Then $\ln h\le-t-\lambda\eta_0t^p+o(t^p)$ and the cost is $ft/\lambda+(E+f\eta_0)t^p+o(t^p)$. At any optimum $k=t/\lambda+O(t^p)$ and $C=O(t^{1/(\gamma+a)})$. Bounded $C$ would give $h\ge\Pr(Y\le u)^k$ for some fixed $0<u<\tau/C$ with $\Pr(Y\le u)>\epsilon$, contradicting feasibility. Hence $C\to\infty$ and $V=\Omega(t^p)$. Equation~(6) forces $V=O(t^p)$, so $x=C/t^{1/(\gamma+a)}$ stays bounded away from zero and infinity.

The cost is at least $ft/\lambda+(Hx^{-a}+cx^\gamma)t^p+o(t^p)$. The bracket is strictly convex in $\ln x$ and uniquely minimized at $C_0$. Taking $\eta_0\downarrow0$ fixes $x\to C_0$ and the excess source count in Eq.~(8). The sum threshold $kz\asymp L^{1-1/(\gamma+a)}$ changes from vanishing to diverging at $\gamma=1/(\alpha+1)$, while $kz^a\asymp L^p$ grows throughout.

\paragraph{No mass at zero}
Suppose $\epsilon=0$ and $F_Y(y)\sim a_0y^\alpha$. By the same integral estimate \cite{rozovsky2020}, $\phi(s)\sim A_0s^{-\alpha}$. Choose $C=\tau[t/(\ln t)^2]^{1/\gamma}$, $s=\alpha C/\tau$, $J=-s\tau/C-\ln\phi(s)=(\alpha/\gamma)\ln t+O(\ln\ln t)$. Then $k=\lceil t/J\rceil$ is feasible and the capacity charge is $o(t/\ln t)$.

For a competitor costing $O(t/\ln t)$, bounded $C$ would require $k=\Omega(t)$ by the all-small-output event. Thus $C\to\infty$ and
\[
 t\le-\ln h\le-k\ln F_Y(\tau/(2C))=k[\alpha\ln C+O(1)],\qquad
 \ln C\le[\ln t-\ln\ln t+O(1)]/\gamma.
\]
These bounds give $b_m^*\sim(f\gamma/\alpha)t/\ln t$. Attainment requires $k\sim(\gamma/\alpha)t/\ln t$, $C^\gamma=o(t/\ln t)$ and $\ln C/\ln t\to1/\gamma$.

If $y_0=\operatorname{ess\,inf}Y>0$, one source with $C=\tau/y_0$ suffices. Bounded cost bounds $k$. Any fixed shortfall below this capacity then leaves a positive chance that all sources fall below $\tau/C$, so $\liminf C\ge\tau/y_0$. This proves the stated limit $f+c(\tau/y_0)^\gamma$.

\section{How many open domains does reliability require?}\label{sec:gate}
Let $A\sim\mathrm{Bin}(d,p_g)$, $p_g=1-q$, $k=dr$ and $0<\delta<1/2$. Conditional on $A=j$, each function has $rj$ available sources. Its shortage probability $h_j=\Pr(\sum_{i=1}^{rj}Y_i<\tau k/C)$ is nonincreasing in $j$ and $h_0=1$. For both source laws $\Pr(Y=0)=\epsilon\in(0,1)$. The system succeeds with probability $S_m=\mathbb E(1-h_A)^m$ at cost $b_m=fdr+I(d)+cC^\gamma$, with $0\le I(d)<\infty$.

\paragraph{Fixed number of domains}
For fixed $d$, set
\begin{equation}\label{eq:fixed}
 a_d=\max\{j\in\{1,\dots,d\}:\Pr(A\ge j)>1-\delta\},\qquad
 b_{d,*}(m)=\frac{fd}{\lambda a_d}L+o(L).
\end{equation}
The cost formula applies when the set is nonempty. If $q^d\ge\delta$, closure of all gates and positive failure probability in every other state preclude feasibility. Otherwise, the strict slack at $a_d$ permits an independent design from Sec.~S1 or S2 with $ra_d=L/\lambda+o(L)$, rounding up to a multiple of $a_d$. Rescaling capacity by $dr$ divided by the required independent source count keeps the sum threshold fixed and costs $o(L)$.

For necessity suppose $r\le\beta L$ with $\beta<1/(\lambda a_d)$. On $A\le a_d$, conditional success is at most $\exp[-m\epsilon^{ra_d}]\le\exp[-e^{(1-\lambda a_d\beta)L}]$. Yet $\Pr(A\ge a_d+1)\le1-\delta$. Even at equality, the loss of success probability at $A=d$ alone is at least $p_g^d[1-(1-\epsilon^{rd})^m]\ge e^{-O(L)}$, larger than the possible gain at $A\le a_d$. This proves the strict quantile rule.

At $q=1/2$, symmetry gives $\Pr(A\ge j)\le3/4$ whenever $j\ge d/2$. For odd $d$ the upper bound is $1/2$ and for even $d$ it is $1/2+\Pr(A=d/2)/2\le3/4$. Thus $\delta<1/4$ implies $a_d/d<1/2$ on every feasible fixed branch. Its leading coefficient exceeds $2f/\lambda$, which the growing designs below attain. Any bounded subsequence contains a fixed $d$ subsequence, so the growing optimum then applies to all symmetric designs.

\paragraph{Growing number of domains}
Let $d\to\infty$, $w=\ln L$ and $a_L=\min\{j:h_j\le e^w/m\}$. Below $a_L$ conditional success is at most $\exp(-e^w)$, so feasibility ensures existence of $a_L$ and $\Pr(A\ge a_L)\ge1-\delta-\exp(-e^w)$. The binomial central limit theorem and $h_{a_L}\ge\epsilon^{ra_L}$ give
\begin{equation}\label{eq:quantile}
 \frac{L-w}{\lambda}\le N:=ra_L
 \le p_gk-[z_\delta+o(1)]\sqrt{p_gq\,rk},
 \qquad z_\delta=\Phi_{\rm N}^{-1}(1-\delta)>0 .
\end{equation}
The quantile penalty exceeds $w$ in order since $r\sqrt d\ge\sqrt k=\Omega(\sqrt L)$. Thus $k>L/(p_g\lambda)$ eventually. For any feasible design with $\Delta b_m=b_m-fL/(p_g\lambda)=O(R)$, where $R=o(L)$, we obtain
\begin{equation}\label{eq:scale}
 k=\frac{L}{p_g\lambda}+O(R),\qquad N=\frac L\lambda+O(R),\qquad
 v=N/k\to p_g,\qquad L/\sqrt d=O(R).
\end{equation}
Such designs require $C\to\infty$. If $C\le M$ along a subsequence, a continuous positive-output law as in Eq.~(4) gives $h_{a_L}\ge\Pr(Y\le u)^N$ for $0<u<\tau/M$, with $\Pr(Y\le u)>\epsilon$. For binary sources choose $0<x<\min(1-\epsilon,\tau/M)$. Exactly $\lfloor xN\rfloor$ working sources imply failure and have probability $\exp[-N\mathcal D(x\Vert1-\epsilon)+O(\ln N)]$, where $\mathcal D$ is binary relative entropy. Since $\mathcal D(x\Vert1-\epsilon)<\lambda$, both bounds contradict $h_{a_L}\le e^w/m$.

\section{A common proof of the optimal cost laws}\label{sec:joint}
Take $d\to\infty$, $I(d)\sim gd^\nu$, $\nu>1/2$, $s_\nu=2/(2\nu+1)$ and $\chi=\chi_\nu=\nu s_\nu$. Use $Q,D_\nu,E_\nu$ from Sec.~5. The lower bounds apply to the liminf of the normalized excess cost of every feasible sequence. The allocation laws require convergence to the optimal coefficient.

\paragraph{Domain outages}
For binary output take $0<\gamma<2\nu$ and $R=L^\chi$. For Eq.~(4) take $R=L^{\max(\chi,p)}$. It suffices to consider subsequences with $\Delta b_m=O(R)$. Using $r=k/d$ in Eqs.~\eqref{eq:quantile} and \eqref{eq:scale} gives
\begin{equation}\label{eq:domain}
 \Delta b_m\ge[Q+o(1)]L/\sqrt d+[g+o(1)]d^\nu,\qquad
 Q=\frac{fz_\delta\sqrt q}{p_g^{3/2}\lambda}.
\end{equation}
If $R=L^\chi$, positivity forces $d=\Theta(L^{s_\nu})$. After division by $R$ the lower bound is $\Phi(y)+o(1)$, where $y=d/L^{s_\nu}$ and $\Phi(y)=Qy^{-1/2}+gy^\nu$. Its unique minimum $E_\nu$ occurs at $y=D_\nu$, where $QD_\nu^{-1/2}=2\nu g D_\nu^\nu$. For $\nu=1$ the minimizer and coefficient reduce to $D_{\rm d}$ and $E_{\rm d}$ of Eq.~(10). This proves the binary lower bound in Eq.~(11) and the bound below $\gamma_c$ in Eq.~(15).

\paragraph{Low output in open domains}
When $p\ge\chi$, $C=O(L^{1/(\gamma+a)})$ and $C\to\infty$ by Sec.~S3. At $A=a_L$ the $N$ available sources have effective capacity $vC$. Since $N[\tau/(vC)]^a=\Omega(L^p)$, Eq.~(6) applies and
\[
 -\lambda N+DN[\tau/(vC)]^a+o(LC^{-a})=\ln h_{a_L}\le-L+w.
\]
Thus $LC^{-a}=O(R)$ and $C=\Theta(L^{1/(\gamma+a)})$. Combining the lower bound for $N$ with its upper bound in Eq.~\eqref{eq:quantile}, and using $v\to p_g$, yields
\begin{equation}\label{eq:joint}
 \Delta b_m\ge QL/\sqrt d+gd^\nu+H_gLC^{-a}+cC^\gamma+o(R),
 \qquad H_g=H/p_g^{1+a}.
\end{equation}
Each term is $O(R)$, so the substitutions introduce only $o(R)$ errors. At $p=\chi$ division by $R$ gives $\Phi(y)+H_g x^{-a}+cx^\gamma$ to leading order, with $x=C/L^{1/(\gamma+a)}$. The unique minimizing pair $(D_\nu,C_g)$ gives $E_\nu+E_g$. For $p>\chi$, attaining $E_g$ forces $x\to C_g$ and both domain costs to be $o(L^p)$. Equivalently,
\begin{equation}\label{eq:window}
 L^{2(1-p)}=o(d),\quad d=o(L^{p/\nu})
 \quad\Longleftrightarrow\quad
 L^{1-p/\nu}=o(r),\quad r=o(L^{2p-1}).
\end{equation}
\paragraph{One construction for all three regimes}
Reserve $\eta_L=1/L$ of the failure budget for shortages conditional on enough open gates. Select $N_0$ independent sources and capacity $C_{\rm eff}$ with shortage probability at most $\eta_L/m$. In Secs.~S1 and S2 this amounts to replacing $t$ by $L+\ln L$. For binary output, both $N_0-L/\lambda$ and $C_{\rm eff}^\gamma$ are $O((L\ln L)^{\gamma/(\gamma+1)})=o(L^\chi)$ for $\gamma<2\nu$. For continuous positive output, use Eq.~\eqref{eq:private} with prices $f/p_g,c/p_g^\gamma$ and let $\eta_0$ decrease sufficiently slowly to absorb the tail remainder. Then
\begin{equation}\label{eq:effective}
 C_{\rm eff}\sim p_g C_gL^{1/(\gamma+a)},\qquad
 N_0=\frac L\lambda+\frac{D\tau^a(p_gC_g)^{-a}}{\lambda^2}L^p+o(L^p).
\end{equation}
For binary output or $p\le\chi$, fix any $y>0$ and set $r=\lceil L^{1-s_\nu}/(p_g\lambda y)\rceil$. For $p>\chi$, set $r=\lceil K L^\beta\rceil$ with $K>0$ and $\max(0,1-p/\nu)<\beta<2p-1$. This interval is nonempty since $p>\chi>1/2$. Any fixed integer $r\ge1$ also works if $p>\nu$. In every case choose
\begin{equation}\label{eq:construction}
 a_c=\lceil N_0/r\rceil,\qquad
 d=\min\{j:\Pr(\mathrm{Bin}(j,p_g)<a_c)\le\delta-\eta_L\},\qquad
 C=\frac{dr}{N_0}C_{\rm eff}.
\end{equation}
For $A\ge a_c$, at least $N_0$ sources are available at the unchanged sum threshold $\tau N_0/C_{\rm eff}$. A union bound gives failure probability at most $\eta_L$ in these states, hence at most $\delta$ overall. Inverting the binomial quantile gives
\begin{equation}\label{eq:round}
 d=\frac{a_c+z_\delta\sqrt{q a_c}}{p_g}+o(\sqrt{a_c}),\qquad
 0\le ra_c-N_0<r.
\end{equation}
For binary output or $p\le\chi$, $d\sim yL^{s_\nu}$ and $r=O(L^{1-s_\nu})=o(L^\chi)$. Multiplying Eq.~\eqref{eq:round} by $fr$ gives a gate reserve of $Qy^{-1/2}L^\chi+o(L^\chi)$ above $fN_0/p_g$. Interfaces add $gy^\nu L^\chi+o(L^\chi)$. Since $dr/N_0\to1/p_g$, the continuous private terms add $E_gL^p+o(L^p)$. Choosing $y=D_\nu$ attains the lower bounds, including their sum at equality.

For $p>\chi$, Eq.~\eqref{eq:window} makes both domain costs $o(L^p)$, and rounding costs $O(r)=o(L^p)$. For fixed $r$ the three costs have orders $O(\sqrt L)$, $O(L^\nu)$ and $O(1)$, respectively. Hence fixed $r$ is admissible precisely when $p>\nu$. This completes the proof of Eqs.~(11) and (15).

\section{Mean loss, fluctuations and widespread failure}\label{sec:risk}
For independent gates and a fixed nonnegative source law with $\Pr(Y>0)>0$, suppose $d,T=C/\tau\to\infty$. Set $x=dr/T$ and $\phi(s)=\mathbb E e^{-sY}$. Complete gate closure and the conditional Chernoff bound give, for any fixed $\ell>0$,
\begin{equation}\label{eq:moment}
 q^d\le\mathbb E h_A^\ell\le e^{\ell sx}[q+p_g\phi(s)^{\ell r}]^d .
\end{equation}
If $r\to\infty$, choose $s=\min(1,\sqrt T/r)$ so that $rs\to\infty$ and $sx/d\le T^{-1/2}$. Concavity gives $1-\phi(s)\ge s\,\mathbb E(1-e^{-Y})$, hence $\phi(s)^r\to0$. Thus $\ln\mathbb E h_A^\ell=d\ln q+o(d)$. The conditional binomial law gives
\begin{equation}\label{eq:totalvar}
 \mathbb EF_m=\mathbb E h_A,\qquad
 \operatorname{Var}F_m=\operatorname{Var}(h_A)+m^{-1}\mathbb E[h_A(1-h_A)].
\end{equation}
The squared mean is exponentially smaller than the second moment. The variance lies between $\operatorname{Var}(h_A)$ and $\mathbb E h_A^2+\mathbb E h_A$, both with log rate $\ln q$ per domain. This proves Eq.~(13) when $d\sim D_{\rm d}L^{2/3}$. The fraction lost tends to zero in mean square even though $\ln\mathbb E(mF_m)=L-\kappa L^{2/3}+o(L^{2/3})$ grows.

For $r=r_0$ fixed, complete source outage gives $\mathbb E h_A^\ell\ge(q+p_g\epsilon^{\ell r_0})^d$. In Eq.~\eqref{eq:moment} choose $s=\sqrt T$. Then $sx/d\to0$ and $\phi(s)\to\epsilon$, giving $\ln\mathbb E h_A^\ell/d\to\ln(q+p_g\epsilon^{\ell r_0})$. The mean loss now decays more slowly.

\paragraph{Loss of a fixed fraction}
For $0<\theta<1$ the bounds $q^d\le\Pr(F_m>\theta)\le\mathbb E h_A/\theta$ give the rate $\ln q$ per domain when $r\to\infty$. To allow any $r\ge1$, assume $m/d\to\infty$. Fix $0<t_0<p_g$ and $s>0$. For $A\ge t_0d$,
\[
 h_A\le \exp\{dr[s/T+t_0\ln\phi(s)]\}\to0.
\]
Eventually $h_A\le\theta/2$ on these states. Bounding the two binomial tails yields
\begin{equation}\label{eq:loss}
 q^d\le\Pr(F_m>\theta)\le e^{-d\mathcal D(t_0\Vert p_g)}
                  +e^{-m\mathcal D(\theta\Vert\theta/2)} .
\end{equation}
After dividing the logarithm by $d$, take the limit superior and let $t_0\downarrow0$. Since $-\mathcal D(0\Vert p_g)=\ln q$, we have $-\ln\Pr(F_m>\theta)\sim(-\ln q)d$. All cost-optimal sequences of Sec.~S4 satisfy $d\le k=O(L)$ and $C\to\infty$. For $p>\nu$, the choice $r=r_0$ gives $\Pr(F_m>\theta)=m^{-\xi+o(1)}$ with $\xi=(-\ln q)/(p_g\lambda r_0)$.

For $d\sim D_\nu L^{s_\nu}$ at the cost optimum, write $\Delta b_m\sim E_*L^\chi$. Here $E_*=E_\nu$ for binary output with $\gamma<2\nu$ or continuous positive output with $\gamma<2\nu a$, and $E_*=E_\nu+E_g$ at the continuous boundary. Since $s_\nu/\chi=1/\nu$,
\begin{equation}\label{eq:lossprice}
 -\ln\Pr(F_m>\theta)\sim(-\ln q)D_\nu(\Delta b_m/E_*)^{1/\nu}.
\end{equation}
For independent functions at $h=\delta_m\sim-\ln(1-\delta)/m$, let $n=\lfloor\theta m\rfloor+1$. The binomial mass at $n$ has logarithm $-\theta m\ln m+O(m)$ by Stirling's formula. The bound $\Pr(F_m>\theta)\le 2^m h^n$ gives the same leading term.

\section{The efficient frontier at a prescribed budget}\label{sec:frontier}
Under the assumptions of Secs.~S3 and S4, take Eq.~(4) and $\gamma<2\nu a$. For feasible symmetric sequences with $d\to\infty$, define
\begin{equation}\label{eq:axes}
 X_m=\frac{\Delta b_m}{L^\chi},\qquad y_m=\frac d{L^{s_\nu}},\qquad
 R_m=\frac{-\ln\Pr(F_m>\theta)}{L^{s_\nu}},\qquad \zeta=-\ln q .
\end{equation}
For $\limsup X_m<\infty$, Eq.~\eqref{eq:domain} bounds $y_m$ away from zero and infinity. Equations~\eqref{eq:scale} and \eqref{eq:loss} then give, together with that bound,
\begin{equation}\label{eq:envelope}
 X_m\ge\Phi(y_m)+o(1),\qquad R_m=\zeta y_m+o(1).
\end{equation}
The construction in Eq.~\eqref{eq:construction} attains both limits at every fixed $y>0$. Since $\Phi$ decreases up to $D_\nu$ and increases thereafter while $\zeta y$ increases throughout, the efficient branch is $(\Phi(y),\zeta y)$ for $y\ge D_\nu$.

Let $\mathcal A_{\mathcal B}$ consist of these feasible sequences with $\limsup X_m\le\mathcal B$. This budget applies to the limiting coefficient and permits smaller-order remainders of either sign. For $\mathcal B<E_\nu$ the set is empty. Otherwise let $y_+(\mathcal B)\ge D_\nu$ solve $\Phi(y)=\mathcal B$. Every limit point of $y_m$ satisfies $\Phi(y)\le\mathcal B$, hence $\limsup R_m\le\zeta y_+(\mathcal B)$. The construction at $y_+(\mathcal B)$ attains that limit, proving
\begin{equation}\label{eq:budget}
 \sup_{\mathcal A_{\mathcal B}}\liminf_{m\to\infty} R_m=\zeta y_+(\mathcal B).
\end{equation}
Substitution of $y=uD_\nu$ gives Eq.~(18). The first derivative of $\Phi(uD_\nu)/E_\nu$ at $u=1$ vanishes and the second is $\nu/2$. At $\gamma=2\nu a$ the private minimum in Eq.~\eqref{eq:joint} adds $E_g$ for every $y$. The minimum budget becomes $E_\nu+E_g$ and the best rate is $\zeta y_+(\mathcal B-E_g)$.

\section{Finite designs and risk bounds}\label{sec:finite}
\paragraph{Feasible designs in Figs.~2--4}
For Fig.~2 we use $h\le e^{k[sz+\ln\phi(s)]}\le\delta_m$ at fixed test points $s>0$. The matched mixture is $0.4\,U(0,0.5)+0.6\,U(0,3)$. In Figs.~3 and 4 we combine a conditional Chernoff bound for $h_{a_c}$ with a Berry--Esseen bound \cite{korolev2010},
\[
 1-S_m\le m h_{a_c}+\Pr(A<a_c)
 \le m h_{a_c}+\Phi_{\rm N}\!\left(\frac{a_c-1-d/2}{\sqrt{d/4}}\right)+0.56/\sqrt d .
\]
For Fig.~4 use $\ln m\le L_0+1$ and $\psi(s)=(1+s/\alpha)^{-\alpha}$ or $(1-e^{-2s})/(2s)$ for Gamma or uniform output, respectively. All 32 bounds are below $0.05$.

\paragraph{Minimum risk at fixed budget}
Use the parameters of Sec.~6.1 and change only $(\nu,\gamma)$ from $(3/4,9/4)$ to $(1,1/2)$ for the comparison below $\gamma_c$. Among $N$ available sources the number of positive outputs is $\mathrm{Bin}(N,0.92)$. Given $j>0$ positives, their sum has a Gamma law of shape $j$ and rate one. With $x=dr/C$, averaging gives
\begin{equation}\label{eq:survival}
 v_N(x)=e^{-x}\sum_{\ell=0}^{N-1}\Pr\{\mathrm{Bin}(N,0.92)\ge\ell+1\}
            \frac{x^\ell}{\ell!},\qquad v_0=0 .
\end{equation}
With $w_j=2^{-d}\binom dj$ and $h_j=1-v_{rj}(x)$, reliability and majority-loss risk are
\begin{equation}\label{eq:metrics}
 S_m=\sum_{j=0}^d w_j(1-h_j)^m,\qquad
 \mathcal P_m=\sum_{j=0}^d w_j\Pr\{\mathrm{Bin}(m,h_j)>m/2\}.
\end{equation}
Enumerate integer pairs with $fdr+gd^\nu<B$. Risk decreases with $C$, so enclose the maximum $C_B=[(B-fdr-gd^\nu)/c]^{1/\gamma}$ between rational endpoints $C_\pm$. Exclude pairs if $2^{-d}>0.05$, $S_m(C_+)<0.95$ or $2^{-d}$ exceeds the best feasible risk in their class. For the remaining pairs, $S_m(C_-)\ge0.95$ and $\mathcal P_m(C_+)\le\mathcal P_m(C_B)\le\mathcal P_m(C_-)$. Minimize both bounds within each class.

We bracket roots by integer comparisons and evaluate exponential series and binomial recurrences with 85-digit directed rounding. Chernoff intervals cover tails below $10^{-45}$. All 16 relative optimality gaps are below $7.81\times10^{-8}$. Both endpoints give the same value to three significant figures in Table~\ref{tab:pareto_risks}.

\begin{table}[H]
\centering
\small
\setlength{\tabcolsep}{8pt}
\renewcommand{\arraystretch}{1.12}
\caption{Minimum majority-loss probabilities at fixed budget $B$ and $S_m\ge0.95$. In every row the lower risk occurs at $r=1$.}
\label{tab:pareto_risks}
\begin{tabular}{lrrcrcr}
\toprule
 & & &\multicolumn{2}{c}{$r=1$}&\multicolumn{2}{c}{$r\ge2$}\\
Regime & $m$ & $B$ & $(d,r)$ & $\mathcal P_m$ & $(d,r)$ & $\mathcal P_m$\\
\midrule
$\gamma>\gamma_c$ & 100 & 50 & $(36,1)$ & $1.06\times10^{-8}$ & $(20,2)$ & $2.00\times10^{-5}$ \\
$\gamma>\gamma_c$ & 100 & 60 & $(43,1)$ & $1.79\times10^{-10}$ & $(24,2)$ & $1.51\times10^{-6}$ \\
$\gamma>\gamma_c$ & 1000 & 50 & $(37,1)$ & $5.18\times10^{-9}$ & $(16,2)$ & $1.53\times10^{-5}$ \\
$\gamma>\gamma_c$ & 1000 & 60 & $(44,1)$ & $9.00\times10^{-11}$ & $(24,2)$ & $1.49\times10^{-6}$ \\
\midrule
$\gamma<\gamma_c$ & 100 & 25 & $(16,1)$ & $1.53\times10^{-5}$ & $(9,2)$ & $1.95\times10^{-3}$ \\
$\gamma<\gamma_c$ & 100 & 30 & $(19,1)$ & $1.91\times10^{-6}$ & $(11,2)$ & $4.88\times10^{-4}$ \\
$\gamma<\gamma_c$ & 1000 & 25 & $(16,1)$ & $1.53\times10^{-5}$ & $(9,2)$ & $1.95\times10^{-3}$ \\
$\gamma<\gamma_c$ & 1000 & 30 & $(19,1)$ & $1.91\times10^{-6}$ & $(11,2)$ & $4.88\times10^{-4}$ \\
\bottomrule
\end{tabular}
\end{table}

At $B=50$ and $r\ge2$, the optimum moves from $(20,2)$ at $m=100$ to $(16,2)$ at $m=1000$. Fewer sources and interfaces leave more of the budget for capacity. With one gate open, the resulting shortage probabilities per function are $0.739$ and $0.422$, on opposite sides of $1/2$.

\bibliographystyle{elsarticle-num}
\bibliography{references}